%% file: main.tex
\documentclass[numberedappendix,useAMS,usenatbib,letterpaper]{mn2e}
\usepackage[pass]{geometry}
\usepackage{amssymb,amsmath}
\usepackage{verbatim}
\usepackage{color}
\usepackage{booktabs}
\usepackage{float}

\usepackage{needspace}
\usepackage{enumitem}
\usepackage{caption}
\usepackage{subfig}
\usepackage[commandnameprefix=always]{changes}
\usepackage{graphicx}
\usepackage{cuted}
\usepackage{stfloats}
\renewcommand{\dbltopfraction}{0.9}
\renewcommand{\dblfloatpagefraction}{0.7}
\renewcommand{\textfraction}{0.1}
\definecolor{linkcolor}{rgb}{0,0,0.25}
\usepackage{hyperref}
\definecolor{linkcolor}{rgb}{0,0,0.25}
\hypersetup{
  colorlinks=true,
  linkcolor=linkcolor,
  citecolor=linkcolor,
  filecolor=linkcolor,
  urlcolor=linkcolor
}
\newcounter{address}
\DeclareMathAlphabet{\mathsc}{OT1}{cmr}{m}{sc}
\def\testbx{bx}%
\DeclareRobustCommand{\ion}[2]{%
\relax\ifmmode
\ifx\testbx\f@series
{\mathbf{#1\,\mathsc{#2}}}\else
{\mathrm{#1\,\mathsc{#2}}}\fi
\else\textup{#1\,{\mdseries\textsc{#2}}}%
\fi}

\title[Phase Spirals in Gaia DR4]
{Phase Spirals across Galactic Discs III: Measuring the Macro Spiral in Gaia DR4}

\author[Vandana G. Kaushik et al.]
{\parbox{\textwidth}{Vandana G. Kaushik$^1$, Jason A. S. Hunt$^1$, Kiyan Tavangar$^2$, Kathryn V. Johnston$^2$, Adrian M. Price-Whelan$^3$}
\\
\\
$^{1}$ School of Mathematics \& Physics, University of Surrey, Stag Hill, Guildford, GU2 7XH, UK\\
$^{2}$ Department of Astronomy, Columbia University, New York, NY 10027, USA\\
$^{3}$ Center for Computational Astrophysics, Flatiron Institute, 162 5th Av., New York City, NY 10010, USA\\
}
\pagerange{\pageref{firstpage}--\pageref{lastpage}}
\pubyear{2026}

\begin{document}
\maketitle
\label{firstpage}

\begin{abstract}
Samples of stars in the local Milky Way disc in Gaia DR2 revealed the existence of a spiral pattern in their vertical phase-space: a signature of disc disequilibrium, and record of how stars responded to past perturbations. Using the Gaia DR4 radial velocity sample, we map the properties -- amplitude, pitch, and phase angles of both one-armed and two-armed phase spirals in vertical action-angle coordinates across the disc using bins of guiding radius ($R_\mathrm{G}$) and azimuth ($\theta_{\phi}$). Our maps confirm and clearly define large-scale correlations in these properties. Morphologically, we find several distinct arc-like features at different $R_\mathrm{G}$ which have large amplitude $m=1$ micro spirals of similar phase and pitch angle. If we assume that the most dominant of these are associated with a single perturbation whose signature has now wrapped multiple times around the Milky Way, we infer that the interaction must have taken place $T = 0.79 \substack{+0.17 \\ -0.17}$ Gyr ago, similar to past passages of the Sagittarius Dwarf Galaxy. On the other hand, the alignment and apparent extent of the individual arcs suggest that each might have formed from an independent event. We conclude that this data set holds the clues to unlocking the mystery of what the phase spirals are telling us about their own origins.

\end{abstract}


\input{Sections/Final_draft_windingtime}

\bibliographystyle{mnras}
\bibliography{references}

\label{lastpage}
\end{document}

%% file: Sections/Final_draft_windingtime.tex
\section{Introduction}\label{introduction}

The Gaia mission \citep{Gaia2016a, Gaia2016b} has revolutionised the study of Galactic dynamics by providing precise astrometric measurements for more than a billion stars. For a subset of these, it has also provided radial velocity measurements, enabling the construction of 6D phase-space sample. The increasing availability of precise astrometric and spectroscopic data has revealed a variety of non-equilibrium structures within the Galactic disc. These structures provide us an opportunity to understand the dynamical processes which have formed them, and in turn the dynamical history and evolution of the Milky Way. 

Among the different signatures of Galactic disequilibrium, vertical phase spirals, first identified by \citet{Antoja2018} using Gaia DR2, appear as spiral structures in the \(z-v_z\) phase-space. These structures develop as perturbations to the Galactic disc displace stars from their equilibrium vertical motions, leading to a progressive phase difference between their vertical oscillations. This process of phase-mixing produces the characteristic spiral or winding pattern. The resulting structures exhibit different morphologies: one-armed (\(m=1\)) spirals, associated with the asymmetry in the vertical distribution of stars above and below the Galactic plane (bending motions), and two-armed (\(m=2\)) spirals, associated with a more symmetric vertical response (breathing motions). \citet{Hunt2022} demonstrated a transition between these two morphologies across the Galactic disc, identifying two-armed breathing spirals in the inner Milky Way and one-armed spirals around the Solar neighbourhood and beyond. The phase spirals may be attributed to perturbations from satellite interactions, particularly the Sagittarius (Sgr) dwarf galaxy, or may be associated with internal Galactic processes, such as the formation and evolution of the Galactic bar and spiral arms, the torque from a distorted dark matter halo, and subhalos \citep[see][for a full review of the literature]{Gaiareview2025}. Understanding the morphology and spatial distribution of these structures can therefore provide important clues about the timing and nature of past perturbations. 

The morphological properties of a phase spirals --- the number of arms, amplitude, pitch and phase angles of the phase spirals --- varies with both its current position in the disc, and the orbital properties of the stars, e.g. the angular momentum, $J_\phi$ (or guiding radius $R_\mathrm{G}$) and the conjugate angle $\theta_\phi$ \citep[e.g.][]{Hunt2022, Antoja2023, Tavangar2026a, Tavangar2026b}, as do the stellar population properties (e.g., age and metallicity) of the stars that make up the phase spirals \citep{Laporte2019, Bland-Hawthorn2019, Frankel2025, Widmark2026}. These variations carry physical meaning, as they are indirect tracers of the origin of the phase spirals. For example, the pitch encodes how long the spiral has been winding in the potential, and the amplitude reflects the strength of the initial perturbation. Thus, these variations can in principle help infer the winding time (or the time elapsed since the perturbation) and the disc's gravitational potential. 

However, in practice, converting the pitch of individual phase spirals into a winding time is unreliable for three main reasons. First, the choice of assumed potential can yield different winding times. Secondly, the disc self gravity changes the evolution of the phase spirals away from pure phase-mixing \citep{Widrow2023}. In a self-gravitating system the phase spirals do not start winding immediately following the perturbation, but have a delay time and slower winding as a function of Galactic radius \citep{Tavangar2026a}, an effect estimated at $\sim300$ Myr in the Solar neighbourhood by \mbox{\cite{AsanoAntoja2025}}. Thirdly, a single phase spiral cannot distinguish one impulsive event from a combination of origins, or repeated overlapping perturbations. 

\cite{Tavangar2026b} overcome these limitations by tracking the properties of the phase spirals, hereafter referred to as `micro spirals', across a range of $R_\mathrm{G}$ and $\theta_{\phi}$, that creates a coherent structure referred to as the `macro spiral'. Its shape does not depend on the vertical winding within a bin but is set by how the perturbation response shears across the disc through differential rotation, which is insensitive to the local self gravitating response. Hence, the macro spiral is not subject to the same delay as the micro spiral and can provide a better estimate of the winding time. However, precisely mapping the macro spiral requires 6D data over an area of the disc sufficient to resolve multiple wraps. 

\begin{figure*}
    \centering
    \includegraphics[width=\textwidth]{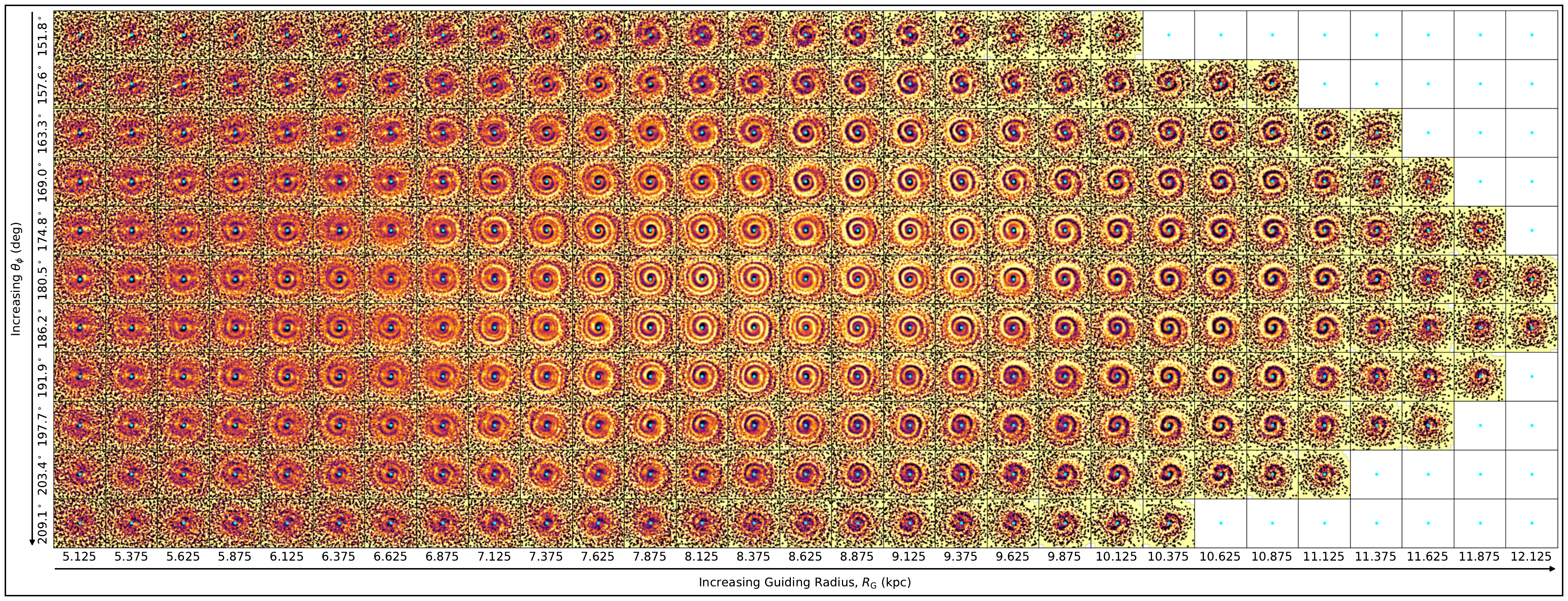}
    \caption{The vertical phase spirals in the action-angle coordinates $\sqrt{J_z} \cos(\theta_{z})$ and $\sqrt{J_z} \sin(\theta_{z})$, for stars within $d_{xy} < 3$ kpc, binned discretely (non over-lapping bins) in $R_\mathrm{G}$ ($0.25$ kpc, increasing from left to right) and $\theta_{\phi}$ ($5.7^{\circ}$, increasing from top to bottom). Each panel spans $5$ to $-5$ $\sqrt{\mathrm{kpc\,km\,s^{-1}}}$ on both axes, and the colour shows the relative density of the spirals with respect to the background. The empty bins contain less than 5000 stars.}  
    \label{fig:psplot}
\end{figure*}


In this letter, we use the Gaia DR4 radial velocity sample to measure both \(m=1\) and \(m=2\) phase spirals across $R_\mathrm{G}$ ($5.0$ - $12.25$ kpc) and $\theta_{\phi}$ ($150^{\circ} - 210^{\circ}$). In each bin, we quantify the morphological properties of the phase spirals. We then combine these properties to obtain the macro spiral structure, and use the \(m=1\) component to estimate the winding time. 

\section{phase spirals in DR4 Data}\label{data}


\subsection{Sample Selection}\label{sampleselection}
We use the stellar positions and velocities ($x,y,z,v_x,v_y,v_z$) of all stars with radial velocity information ($84$ million stars) in Gaia DR4 \citep{Gaia2026Full, Gaia2026RVS}. We correct the \texttt{parallax} of all stars by subtracting the \texttt{tentative\_parallax\_bias} column from it and compute distances by inverting the corrected parallax. Since the inverse parallax distances are biased at low signal-to-noise ratio, we apply a relative parallax error cut of 20 percent (i.e. $\varpi/\sigma_{\varpi} > 5$). We also use a radial velocity uncertainty cut of $\sigma_{\mathrm{RV}} < 10$ km/s. Similar to \citet{Hunt2022}, we also restrict the sample of stars within a cylindrical distance of $d_{xy} < 3$ kpc from the Sun to reduce the effects of dust extinction. After the selection cuts, our sample contains about $47$ million disc stars.

\subsection{Coordinate Set Up}\label{coordsetup}
We transform the stellar positions and velocities from the Gaia-observed (Solar system barycentric) ICRS reference frame to Galactocentric Cartesian and cylindrical coordinates, using a Sun Galactic centre distance of $R_{\odot}$ = 8.275 kpc \citep{GravityCollab2019}, $z_{\odot}$  = 20.8 pc \citep{BennettandBovy2019}, and the solar velocity relative to the Galactic center [u,v,w] = [8.4, 251.8,8.4] km s$^{-1}$ \citep{Reid2020, GravityCollab2019}. We adopt the default right-handed Galactocentric frame of \texttt{astropy}, in which the Galaxy rotates clockwise when viewed from the Galactic North pole, so the azimuthal angle decreases in the direction of rotation. We then compute the actions ($J_\mathrm{R}, J_\phi, J_z$) and conjugate angles ($\theta_\mathrm{R}, \theta_\phi, \theta_z $) using the Stackel Fudge \citep{Binney2012} in the \texttt{MilkyWayPotential(v2)} from \texttt{gala} \citep{gala}.  

Grouping stars by their orbital properties selects stars which have experienced similar perturbations \citep[e.g.][]{Gandhi2022,Hunt2022,Darragh-Ford2023}. A local sample contains stars with a wide range of guiding radii, and therefore, a wide range of vertical frequencies. Since phase spirals formed from these stars wind up at different rates, combining them using their present day properties creates a superposition of different phase spirals, which blurs out the recovered spiral. However, stars with similar $R_\mathrm{G}$ and $\theta_\phi$ experience similar vertical forces, and wind up at similar rates. Therefore, grouping them preserves the spiral’s coherent structure and produces a sharper signal.


\section{Results I: Mapping phase spirals Properties Across the Disc}\label{stats}
Figure \ref{fig:psplot} shows the phase spirals binned by $R_\mathrm{G}$ and $\theta_{\phi}$ where $R_\mathrm{G}: 5.0 \leq R_\mathrm{G} \leq 12.25$ and $\theta_{\phi}: 150^{\circ}\leq \theta_\phi \leq210^{\circ}$, for stars within $d_{xy}<3$ kpc. Following the binning of stars, we recentre the phase spirals in each bin by shifting the origin to the density weighted centre, described in detail in Kaushik et al. (in prep). This accounts for variations in the local midplane \mbox{\citep{Beane2019}} that would otherwise bias the parameter estimation in Section \mbox{\ref{stats}}. We then plot the phase spirals in action–angle coordinates $\sqrt{J_z} \cos(\theta_{z})$ and $\sqrt{J_z} \sin(\theta_{z})$. The larger 6D sample in DR4 allows us to resolve phase spirals confidently out to $R_\mathrm{G} = 12.5$ kpc, compared with $R_\mathrm{G} \approx 10.5$ kpc when we apply the same method to DR3. In the inner bins the imprint of midplane extinction is clear, but the $m=1$ spirals are visible above this effect.

In order to recover the macro spiral, we measure the properties of the phase spirals (amplitude, pitch, and phase) using the basis-function expansion (BFE) method of \citet{Tavangar2026a}. For this quantification, we re-divide the $d_{xy}<3$ kpc sample into overlapping (moving) bins in $R_\mathrm{G}$ and $\theta_\phi$ rather than the discrete grid shown in Figure \ref{fig:psplot}. In $R_\mathrm{G}$, each bin has a width of $0.25$ kpc, and the bin centres are spaced by $0.125$ kpc ($50\%$ overlap) in the range $5.125 \leq R_\mathrm{G} \leq 12.375$ kpc. In $\theta_\phi$, each bin has a width of $5.7 ^{\circ}$ or $0.10$ rad, and the bin centres are spaced by $2.9^{\circ}$ ($0.05$ rad), so that the bins cover $149^{\circ} \leq \mathrm{\theta_\phi} \leq 212^{\circ}$. This gives $59 \times 12$ bins, with each bin overlapping its neighbour by half its width in each coordinate.

The amplitude of each component is measured from the BFE coefficients, relative to the axisymmetric background ($A_1/A_0$ for \(m=1\) and $A_2/A_0$ for the \(m=2\) component). We measure the pitch angles by fitting a logarithmic spiral to each bin. Additionally, for each bin, we also measured the phase directly, as the argument of the complex \(m=1\) and \(m=2\) BFE coefficients at a common reference action $J_{z, \rm ref}$. These direct phases show coherent variation across neighbouring bins as seen previously in \cite{Darragh-Ford2023,Widmark2026}. We place $J_{z, \rm ref}$ at the midpoint, in $\sqrt{J_z}$, of the range covered by the fits of at least half of the bins, so that it lies where most bins carry signal rather than at the edges of their individual fit ranges. The $J_{z, \rm ref}$ for \(m=1\) is $24.01$ $\mathrm{kpc\,km\,s^{-1}}$. 

\begin{figure*}
    \centering
    \includegraphics[width=0.95\textwidth]{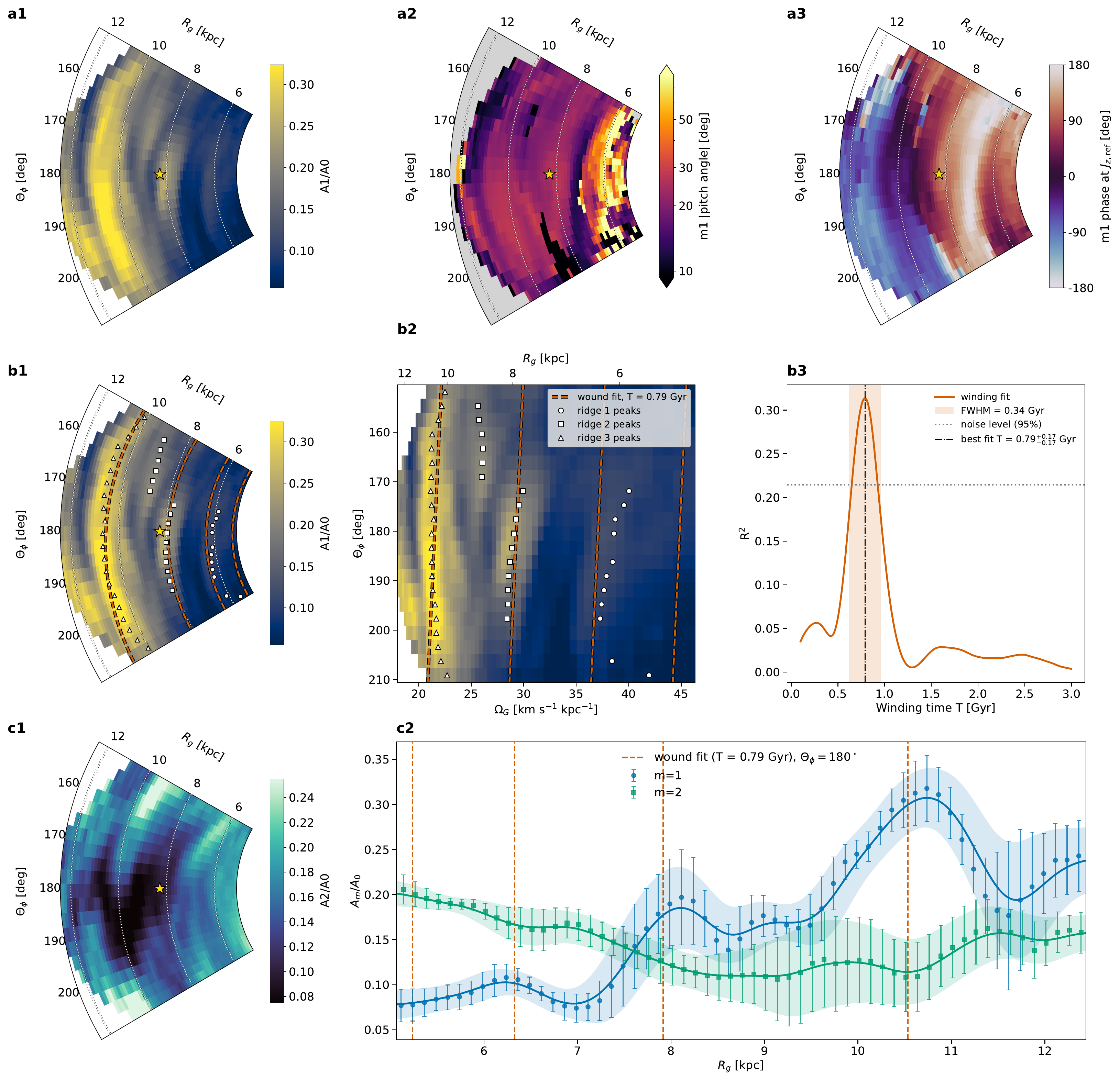}
    \caption{Phase spirals properties and the winding time fit. Polar panels show $R_\mathrm{G}$ as the radial coordinate and $\theta_{\phi}$ as the azimuthal coordinate. The star marks the position of the Sun. \textbf{a1}: Amplitude of \(m=1\) spiral relative to the axisymmetric background, $A_1/A_0$. \textbf{a2}: Absolute \(m=1\) pitch angle from the logarithmic spiral fit, in log scale. \textbf{a3}: \(m=1\) phase angle measured directly from the BFE coefficients at the reference vertical action. \textbf{b1}: The $A_1/A_0$ map from a1, overlaid with the best-fitting wound pattern for $T = 0.79$ Gyr (orange dashed lines), and the amplitude peaks traced along each of the three ridges (white circles, squares, and triangles, from inner to outer). \textbf{b2}: The same map shown against the circular angular frequency $\Omega(R_\mathrm{G})$. In these coordinates, a pattern wound by differential rotation appears as evenly spaced, nearly vertical ridges. \textbf{b3}: Winding periodogram, the fraction of variance in the detrended $A_1/A_0$ map explained by the wound pattern fit, $R^2$, as a function of trial winding times, $T$. The vertical black dashed dotted line marks the best fit $T$ and the orange band shows the error bar $T = 0.79 \substack{+0.17 \\ -0.17}$ Gyr. \textbf{c1}: Amplitude of \(m=2\) spiral relative to the axisymmetric background, $A_2/A_0$. \textbf{c2}: Azimuthally averaged $A_m/A_0$ as a function of $R_\mathrm{G}$ for \(m=1\) (blue circles) and \(m=2\) (green squares). Each point is a star count weighted mean of $A_m/A_0$ over all $\theta_{\phi}$ at that $R_\mathrm{G}$ bin centre. The error bar gives the scatter around the mean, and the solid and shaded bands represent a Gaussian kernel smoothing in $R_\mathrm{G}$ and its scatter.}
    \label{fig:statplot}
\end{figure*}

 Figure ~\ref{fig:statplot} summarizes the properties of the phase spirals across the $R_\mathrm{G}$--$\theta_{\phi}$ plane. The first row shows the fractional amplitudes of the \(m=1\) spiral ($A_1/A_0$, \textbf{a1}), the pitch angle (\textbf{a2}) and phase angle (\textbf{a3}) for the \(m=1\) spiral. We discuss each of these properties in detail in the following section. The second row shows the winding fit (\textbf{b1}, \textbf{b2}) and the best fit winding time (\textbf{b3}) for the \(m=1\) spiral. The third row shows the fractional amplitudes of the \(m=2\) spiral ($A_2/A_0$, \textbf{c1}) and the azimuthally averaged fractional amplitudes as a function of $R_\mathrm{G}$ (\textbf{c2}). In the latter, each point is a star count weighted mean of the fractional amplitude over all $\theta_{\phi}$ windows at that $R_\mathrm{G}$ bin centre, and the error bar gives the scatter about the mean. As the windows overlap (moving bins), neighbouring points share stars and are not independent. The solid curves represent a Gaussian kernel smoothing in $R_\mathrm{G}$ and the shaded band shows its scatter, which bring out the radial structures more clearly. 



\renewcommand{\dbltopfraction}{0.9}      
\renewcommand{\dblfloatpagefraction}{0.99} 
\renewcommand{\textfraction}{0.01}
\setcounter{dbltopnumber}{2}

\subsection{One-armed Spiral (\(m=1\))}
The \(m=1\) amplitude generally increases with $R_\mathrm{G}$, with clear maxima at $R_\mathrm{G} \approx 6.25,  8.125,  10.75$ kpc (Figure ~\ref{fig:statplot}, \textbf{a1}), consistent with earlier work \citep[as summarised in][]{Tavangar2026b}. Weaker features appear at $R_\mathrm{G} \approx 9.125$ kpc, and near the edge of our sample (although, may be affected by sample boundary). The same structure is also visible in the phase spirals grid plot (Figure ~\ref{fig:psplot}), where the strongest signal runs diagonally across the $R_\mathrm{G}$--$\theta_\phi$ plane. In the polar projection (Figure ~\ref{fig:statplot}, \textbf{a1}), these bands appear as arcs of maximum amplitudes, which we interpret as segments of the single macro spiral.  Such a coherent pattern is expected if the disc was disturbed by a single external perturbation, such as a satellite passage, that results in a different magnitude of perturbation for stars in different parts of the disc \citep[e.g.][]{Gandhi2022,Tavangar2026b}. Differential rotation then winds up this pattern into a spiral. We use these arcs to estimate the winding time in section ~\ref{windingtime}. 

The \(m=1\) pitch angle (Figure ~\ref{fig:statplot}, \textbf{a2}), also shows similar arc bands of relatively higher pitches at the location of maximum amplitude, and dark regions of lower pitches, where there are gaps between amplitude peaks. Since a larger pitch angle corresponds to a less tightly wound  spiral, the regions with the strongest \(m=1\) amplitude, host phase spirals that are less tightly wound than their surroundings. Conversely, the lower pitch angles, lie between the amplitude peaks. The inner bands ($R_\mathrm{G} < 7$ kpc) show higher pitch angles but are also noisy. As the \(m=1\) amplitudes are weak there, we do not interpret the inner band as evidence of a radial pitch trend. 

The \(m=1\) phase angle (Figure ~\ref{fig:statplot}, \textbf{a3}), varies smoothly across neighbouring bins, tracing almost similar arcs as the amplitudes. Between $R_\mathrm{G} \approx 7$ kpc and $R_\mathrm{G} \approx 12$ kpc, the phase decreases steadily outwards, by almost one full cycle. Inside $R_\mathrm{G} \approx 7$ kpc, the phase does not seem to continue this trend. The deviations from the purely radial phase cycle  appear to correlate with the gaps between the regions of high amplitude and pitch angle.

\subsection{Two-armed Spiral (\(m=2\))}
The \(m=2\) amplitude peaks in the inner disc, at low $R_\mathrm{G}$, and declines with radius with some weak variations (Figure ~\ref{fig:statplot}, \textbf{c2}). The \(m=2\) amplitude forms a few broad arcs of high amplitude at different $R_\mathrm{G}$ (see Figure ~\ref{fig:statplot}, \textbf{c1}). The signals are strong where we expect the bar and spiral arms. This is consistent with the vertically symmetric breathing response driven by these structures, rather than by a single past perturbation, and we note that two of the arcs are consistent with the location of the Sagittarius and Perseus spiral arms (although there is no corresponding enhancement around the location of the local arm). The $m=2$ power in the inner disc may also simply reflect midplane extinction. For the \(m=2\) component, we see no clear trends in either pitch angles or the phase angles, and thus they are not included in the figure. We leave a more detailed investigation of the $m=2$ spirals to future work.

\section{Results II: Interpretations of the phase spiral Map}\label{windingtime}

The structures in our maps show properties of phase spirals --- amplitude, pitch and phase angles --- that vary coherently across significant fractions of the region of the disc we can see. Moreover, the coherence patterns appear as arcs, which we refer to as macro spirals,  with similar locations across the different properties. These characteristics are consistent with a local perturbation winding up (i.e. phase-mixing) across the $(R_\mathrm{G},\theta_{\phi})$ plane due to the differential rotation of the disc. This section outlines two possible interpretations of these maps.

\subsection{Signatures of a single perturbation.}
One possible interpretation of our maps is that many of the arcs in our maps are all signatures of the same perturbation at a single azimuth $\theta_0$ at time $T$ ago. The multiple coherent arcs we see in our region trace crossings of a continuous $m=1$ spiral that winds multiple times around the Galaxy  \citep[see][]{Tavangar2026b}. Under this assumption, stars at $R_\mathrm{G}$ have  rotated by $\Omega (R_\mathrm{G})\, T$ since the perturbation, where $\Omega (R_\mathrm{G}) = V_c (R_\mathrm{G})/ R_\mathrm{G}$ is the circular angular frequency and $V_\mathrm{c}$ is the circular velocity. Hence we expect our maximum amplitudes at each phase to occur at:
\begin{equation}\label{eq:windfitphase}
    \theta_{\rm max} = \theta_0 - \Omega (R_{\mathrm{G}})T.
\end{equation}
We take $\Omega(R_{\mathrm{G}})$ from the circular velocity of the considered \texttt{MilkyWayPotential(v2)} used for actions. We start from the moving bin map of $A_1/A_0$ between $R_{\mathrm{G}} = 5.0$ and $12.5$ kpc, using bins with at least $2000$ stars. The amplitude generally increases with radius, so we first remove this trend by subtracting a quadratic fit in $ln(R_{\mathrm{G}})$, which only leaves the arcs. We then try a range of winding times from $0.1$ to $3$ Gyr. For each value, we fit the map with the pattern in Eq.~\ref{eq:windfitphase}, and record the fraction of the variation in the map that the fit explains ($R^2$). We refer to $R^2(T)$ as the winding periodogram, and take the winding time at its highest peak between $0.3$ and $3.0$ Gyr as our best estimate. We estimate the uncertainty from the width of this peak. We measure the full width at half maximum (FWHM) directly from the periodogram, taking the peak height above the higher of the two minima on either side, and quote the half-widths on each side of the peak as the lower and upper errors. We find $T = 0.79^{+{0.17}}_{-{0.17}}$ Gyr.

As noted by prior authors \citep[e.g.][]{Antoja2018,Laporte2019,Hunt2022,Yamsiri_2026} this interpretation is supported by the existence of a possible culprit, the Sgr dwarf galaxy, whose recent disc crossings have occurred at similar times \citep[e.g.][]{RuizLara2020,Vasiliev_2020}. The trends in both winding times for the phase spirals \citep[smaller than the derived interaction time for smaller $R_\mathrm{G}$, see][]{Tavangar2026b} and amplitude \citep[increasing with $R_\mathrm{G}$, see][]{Frankel2025} are also consistent with expectations in this scenario.

\subsection{Signatures of Multiple Perturbations}
Several authors have pointed out that phase spirals could arise from multiple perturbations, whether due to disc substructure or dark matter subhalos \citep{Tremaine2023, Frankel2023, Gilman2025}. Panel b2 of Figure ~\ref{fig:statplot} shows that this possibility is worth further investigation, with at least one arc that is not explained in the single-interaction model. Moreover, if our assumed rotation curve is correct, we would expect all the associated arcs to have gradient $T$ in the plotted plane, while the data hints that may not be the case. Finally, the amplitude of all three fitted arcs appears to drop within the map itself at locations that are consistent with a change in pitch and phase angles. This could be indicating that each is a signature of independent interactions, with the length of each arc telling us something about when they occurred.

A more conclusive investigation is beyond the scope of this letter, but the evidence remains tantalizing. 

\section{Summary}
We have mapped the vertical phase spirals in Gaia DR4 across guiding radius and azimuthal angle, using action-angle coordinates and quantified the properties of one-armed (\(m=1\)) and two-armed (\(m=2\)) spirals using a basis function expansion. Our main results are: 
\begin{itemize}
    \item The larger Gaia DR4 radial velocity sample allows us to resolve phase spirals out to $R_{\mathrm{G}} = 12.5$ kpc, compared with $R_{\mathrm{G}} \approx 10.5$ kpc when aplying the same method to DR3 \citep{Tavangar2026b}.
    \item The \(m=1\) amplitude, pitch angle and phase angle vary coherently across neighbouring bins, forming arcs in $R_\mathrm{G}$--$\theta_\phi$ plane. The \(m=2\) component shows a few broad arcs of high amplitude at different $R_{\mathrm{G}}$, potentially correlated with the bar and spiral arms.  
    \item Under the assumption that the series of consecutive \(m=1\) arcs are segments of a single wound up macro spiral structure, we estimate a winding time of $T = 0.79 \substack{+0.17 \\ -0.17}$ Gyr, consistent within error with the second most recent pericentre passage of the Sgr dwarf galaxy, supporting it as a possible origin of the \(m=1\) spiral.
    \item On the other hand, the maps do not yet rule out the possibility that the arcs arise from independent interactions as: (i) there are additional arcs beyond those that were fitted; (ii) those that were fitted do not cleanly align with the same interaction time within the region of the map; and (iii) there are indications of each arc having a finite extent rather than winding entirely around the Galaxy.
\end{itemize}
We conclude that our preliminary exploration of phase spiral maps using {\it Gaia} DR4 charts the direction to converge on origin stories for the phase spirals --- and hence to learn more about the perturbation history of our Galactic disc.  

\section*{DATA AVAILABILITY}
The Gaia DR4 data used in this letter are publicly available from the ESA Gaia Archive (\url{https://gea.esac.esa.int/archive/}). The actions and a description of their calculation are available at \url{https://users.flatironinstitute.org/~gaia/dr4/value_added_catalogs/GaiaSourceWithRv_actions_Price-Whelan}.

\section*{Acknowledgements}
We make use of data from the European Space Agency
(ESA) mission Gaia (\url{http://www.cosmos.esa.int/gaia}),
processed by the Gaia Data Processing and Analysis Consortium (DPAC, \url{http://www.cosmos.esa.int/web/gaia/dpac/consortium}). Funding for the DPAC has been provided by national institutions, in particular the institutions participating in the Gaia Multilateral Agreement. This project was developed in part at the 2026 Gaia Relay in New York City, hosted by the Center for Computational Astrophysics of the Flatiron Institute. This work used computing resources and data services provided by the Flatiron Institute, and computing infrastructure supported by the Scientific Computing Core at the Flatiron Institute, a division of the Simons Foundation. Claude Sonnet 5.5 was used to assist with the implementation of the code for the periodogram analysis. All other aspects of the analysis and writing were conducted without the use of any AI tools. 

V.K. acknowledges the support of UKRI studentship ukri1785. J.H. acknowledges the support of a UKRI Ernest Rutherford Fellowship ST/Z510245/1. K.T. and K.V.J. were supported by Simons Foundation grant 1018465.